%% file: saner2027.tex
\pdfoutput=1
\documentclass[10pt,conference]{IEEEtran}
\usepackage{eso-pic}
\usepackage[T1]{fontenc}
\usepackage{booktabs}
\usepackage{array}
\usepackage{amsmath}
\usepackage{graphicx}
\usepackage{listings}
\usepackage{courier}
\usepackage{upquote}
\usepackage{microtype}
\usepackage{needspace}
\usepackage{xurl}
\usepackage[hidelinks]{hyperref}

\lstdefinestyle{evidence}{
  basicstyle=\ttfamily\footnotesize,
  columns=fullflexible,
  keepspaces=true,
  breaklines=true,
  frame=single,
  xleftmargin=2pt,
  xrightmargin=2pt,
  aboveskip=1pt,
  belowskip=1pt,
  showstringspaces=false,
  upquote=true
}

\title{When Failures Are Treated as Successes:
A Contract-Guided Study of Agent Integrations}

\author{\IEEEauthorblockN{Tairan Dan}
\IEEEauthorblockA{School of Computer Science and Technology\\
Tongji University, Shanghai, China\\
chuzhitairan@tongji.edu.cn}}

\begin{document}
\maketitle
\AddToShipoutPictureBG*{%
  \AtPageUpperLeft{%
    \put(0,-28){%
      \parbox[t]{\paperwidth}{%
        \centering\footnotesize\itshape
        Accepted at the 34th IEEE International Conference on Software Analysis, Evolution and Reengineering (SANER 2027), Research Track.%
      }%
    }%
  }%
  \AtPageLowerLeft{%
    \put(0,18){%
      \parbox[b]{\paperwidth}{%
        \centering\scriptsize
        \parbox{0.86\paperwidth}{\centering
        \copyright~2027 IEEE. Personal use of this material is permitted. Permission from IEEE must be obtained for all other uses, in any current or future media, including reprinting/republishing this material for advertising or promotional purposes, creating new collective works, for resale or redistribution to servers or lists, or reuse of any copyrighted component of this work in other works.}%
      }%
    }%
  }%
}

\begin{abstract}
When an agent framework converts a failed tool result between protocol and runtime formats, the converted object can keep its error text while the host framework treats the call as successful.
Across nine conversion paths in five open-source implementations (Microsoft Agent Framework Python and Go, Google ADK, LlamaIndex, and BeeAI TypeScript), we combine contract analysis with three matched executions: a failed tool call through the original converter, the same failure routed through the host's error channel, and a successful control.
Targeted converter edits and public-API reruns isolate the resulting effects on outgoing requests and runtime policies.
In MAF Python, two adjacent serializers independently drop failure status: fixing only the first restores the wire error while leaving the outgoing Bedrock request marked successful, and an empty error string survives both fixed serializers yet still evaluates to success at the consumer.
In MAF Go, full MCP failure payloads survive while an alternative error-channel mapping changes consecutive-error budget behavior; across 90 sequence--limit combinations (270 directly instrumented runs), identical continue decisions still conceal divergent internal failure counters.
Contract analysis separates one directly supported defect, five conditional cases, two unresolved ordinary-return paths, and one permitted policy contrast.
These findings clarify which conversions must preserve failure status, why regression tests must span composed conversions and inspect step-level policy state, and how contracts determine the expected consumer behavior.
\end{abstract}


\section{Introduction}
Agent frameworks routinely translate tool results across protocol boundaries such as the Model Context Protocol (MCP), AG-UI, and provider request formats.
During translation, a converted result can preserve its call identifier and diagnostic message while still signaling success to the host framework.
Unit tests that check object construction, successful calls, or isolated converters miss this problem because they never follow a failed tool call across the conversion into the downstream policy that reads the host error state.

\textbf{Running example (MAF Python).}
Throughout this paper, we use Microsoft Agent Framework (MAF) Python as our running example.
A tool result sets \texttt{Content.exception} to ``permission denied.''
When the outbound AG-UI serializer converts this result into a wire \texttt{ToolMessage}, it drops the error.
When the inbound serializer reconstructs host content for the Bedrock request encoder, it also drops the error, so the outgoing Bedrock request reports \texttt{status=success}.
Fixing only the outbound serializer restores the wire error without changing the final Bedrock status.
Throughout this paper, ``success'' means the framework's machine-readable status classification, not task completion by the model.

\begin{figure*}[!t]
  \centering
  \includegraphics[width=0.86\textwidth]{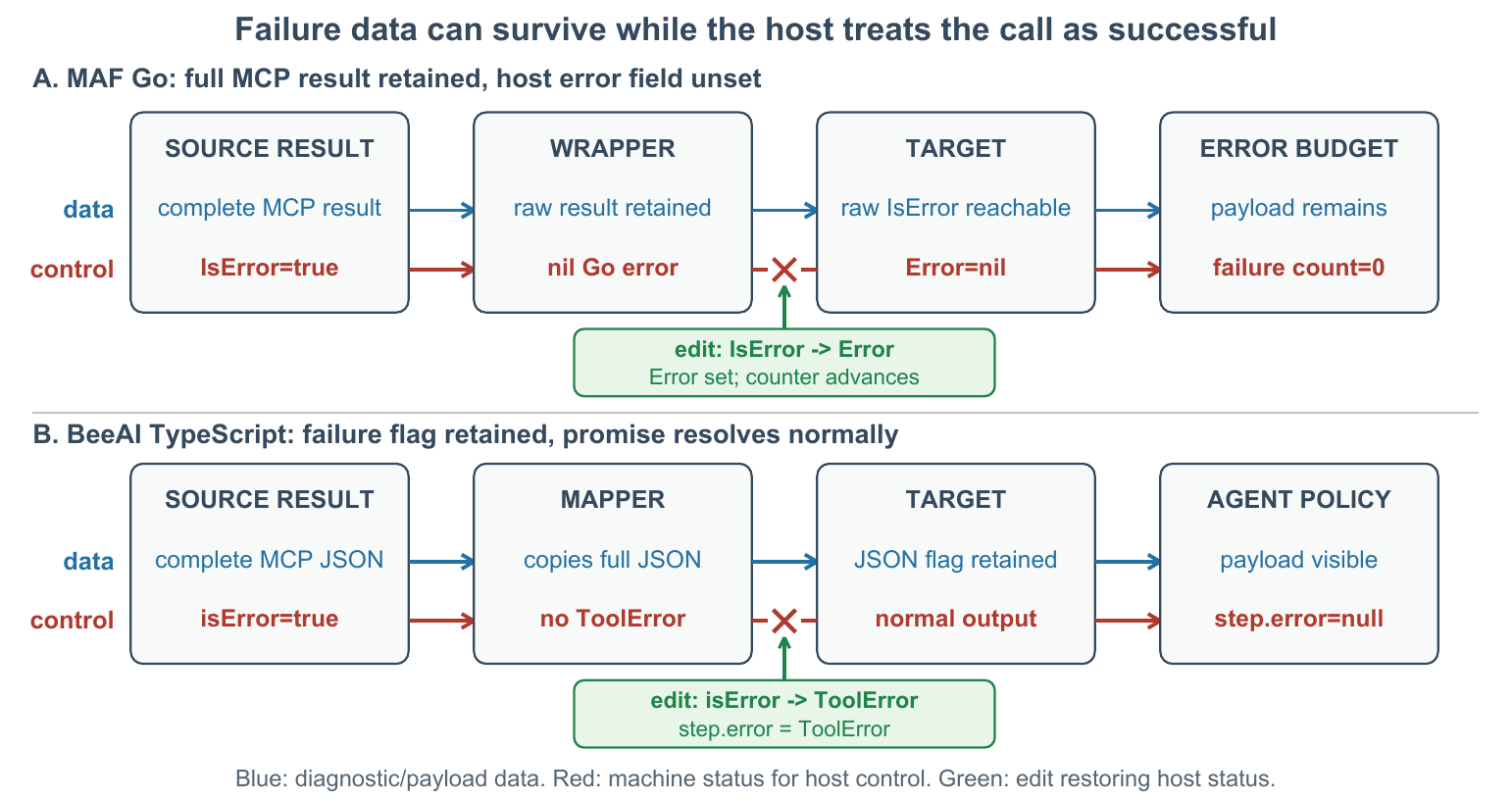}
  \caption{Original converters preserve complete MCP payloads while the host treats failed calls as successful: MAF Go leaves \texttt{FunctionResultContent.}\allowbreak\texttt{Error} unset, and BeeAI resolves normally. Blue paths show data flow; red paths show machine status read by control flow; green callouts mark study edits (BeeAI's rejection preserves diagnostic text and call ID).}
  \label{fig:model}
\end{figure*}

\textbf{Data preservation versus host failure handling.}
MAF Go and BeeAI TypeScript show an even sharper split (Fig.~\ref{fig:model}): their MCP wrappers preserve the \emph{entire} failed MCP result payload.
Yet MAF Go leaves the host error-budget field unset (\texttt{Error=nil}), and BeeAI resolves its promise normally instead of rejecting with \texttt{ToolError}.
Preserving failure data therefore does not guarantee that the host framework's control flow recognizes failure.

\textbf{Why contracts matter.}
A missing host error signal is not automatically a bug.
Serialization for persistence may intentionally omit process-local exception objects, and a documented option may intentionally pass failed tool output to the model as ordinary text.
Evaluating an integration boundary therefore requires separating two questions: (1) does the conversion alter how the first downstream component routes a failed call, and (2) do the applicable protocol rules, API contracts, and tests require preserving that failure status?

We address three research questions:
\begin{itemize}
  \item \textbf{RQ1 (Scope and obligations):} Where do examined conversions cause failed calls to be treated as successful, and how strongly does contract evidence support each defect judgment?
  \item \textbf{RQ2 (Designs and responsibility):} How do integration converters represent failure status, what evidence distinguishes required preservation from permitted loss or transfer, and what do existing first-party tests cover?
  \item \textbf{RQ3 (Mechanisms and observability):} How do failure-routing differences affect outgoing requests and runtime policies, and when do composition, input edge cases, configuration, and call history make those effects observable?
\end{itemize}

\textbf{Contributions.}
This mechanism-oriented case study makes four concrete contributions:
\begin{enumerate}
  \item \textbf{Contract-guided diagnostic model.} We define an operational boundary model ($S\rightarrow M\rightarrow T\rightarrow C$), a three-condition execution relation, and a four-step contract procedure that separate payload preservation, host control routing, and contract obligations (Section~\ref{sec:model}).
  \item \textbf{Cross-framework empirical audit.} Screening 60 candidates across 12 repositories yields 39 retained records (8 main-audit routing paths and 31 comparison records across four mapper designs) plus a pre-scoped BeeAI extension. Matched consumer executions, source edits, and contract analysis classify the 9 executed routing paths into 1 direct defect, 5 conditional cases, 2 unresolved cases, and 1 policy contrast (Sections~\ref{sec:design}--\ref{sec:results}).
  \item \textbf{Deep mechanistic evidence on composition and hidden state.} A 2$\times$2 factorial experiment and empty-string boundary test in MAF Python isolate dual-serializer masking and empty-string consumer behavior; a 90-condition bounded evaluation with 270 directly instrumented native counter traces in MAF Go demonstrates how identical final decisions conceal internal counter divergence and contrasts convention-breaking versus convention-preserving edits (Section~\ref{sec:rq3}).
  \item \textbf{Actionable maintenance guidelines and artifact.} We translate each observed mechanism into concrete regression-testing checks (Section~\ref{sec:implications}) backed by a credential-free artifact and independent static review.
\end{enumerate}

\section{Operational Model and Terminology}
\label{sec:model}

Table~\ref{tab:glossary} summarizes the core terms used throughout the paper and anchors each term to our MAF Python and MAF Go worked examples.

\begin{table}[t]
\caption{Core terminology anchored to our worked examples.}
\label{tab:glossary}
\centering
\footnotesize
\setlength{\tabcolsep}{2.2pt}
\renewcommand{\arraystretch}{1.04}
\begin{tabular}{>{\raggedright\arraybackslash}p{0.19\columnwidth}
                >{\raggedright\arraybackslash}p{0.39\columnwidth}
                >{\raggedright\arraybackslash}p{0.34\columnwidth}}
\toprule
Term & Definition & Worked example \\
\midrule
Source ($S$) & Protocol or runtime result exposing machine-readable failure status. & \texttt{Content.exception} = ``permission denied'' \\
Mapper ($M$) & Local converter (or adjacent pair) translating $S$ to target $T$. & Outbound + inbound AG-UI serializers \\
Target ($T$) & Host representation providing a machine-readable error channel. & Rebuilt \texttt{Content.exception} \\
Consumer ($C$) & First locally executable framework or open-protocol branch reading $T$'s error channel. & Bedrock request encoder (\texttt{status}) \\
Routing difference & Failed call takes the same consumer branch as a successful call, unlike a failure on $T$'s error channel. & Bedrock emits \texttt{status=success} instead of \texttt{error} \\
Preservation obligation & Contract-backed requirement that $M$ connect $S$'s failure class to $T$'s error channel before $C$. & Direct: both APIs define failure on same call lifecycle \\
Policy contrast & Observed routing difference explicitly permitted by pinned tests or maintainer policy. & Contrast: MAF Go MCP nil-error wrapper contract \\
\bottomrule
\end{tabular}
\end{table}

\subsection{Boundary and Three-Condition Execution}
We model an integration path as $S \rightarrow M \rightarrow T \rightarrow C$.
The source $S$ carries a machine-readable failure indicator; the mapper $M$ converts $S$ into a host target representation $T$ that exposes an error channel (an error field, an exception, or a rejected promise); and the consumer $C$ is the first locally executable framework or open-protocol branch that reads $T$'s error state.
A mapper may span adjacent first-party conversions when they jointly determine what $C$ observes, such as MAF Python's paired AG-UI serializers or MAF Go's MCP wrapper plus auto-call target builder.

For each experimental condition, we fix the input or call sequence $u$, configuration $c$, and initial state $s_0$, and compare three deterministic executions through the same consumer $C$:
\begin{itemize}
  \item $F_m$: a failed source result processed by the original mapper;
  \item $F_p$: the same failure routed through $T$'s host error channel;
  \item $S_o$: a successful source result processed by the original mapper.
\end{itemize}
Let $O_c$ denote the consumer's declared status or control branch.
A \emph{routing difference} holds when, for at least one tested condition:
\[
  O_c(F_m,u,c,s_0) = O_c(S_o,u,c,s_0) \ne O_c(F_p,u,c,s_0).
\]
Equality compares the declared status or control branch rather than full object identity.
Between $F_m$ and $F_p$, we hold constant the diagnostic text, call identifier (where applicable), and all other non-status observations, while verifying that every experimental target is valid under the target API.
To confirm causal attribution, we edit the mapper in source and rerun through public framework entry points.

\subsection{Preservation Obligation Procedure}
A routing difference is a behavioral observation, not yet a defect verdict.
To judge whether $M$ has a \emph{preservation obligation} connecting $S$'s failure class to $T$'s error channel, we inspect pinned source code, API documentation, wire schemas, first-party tests, configuration options, and issue snapshots in four steps:
\begin{enumerate}
  \item \emph{Establish authority and scope.} Verify that $S$'s failure flag is the authoritative outcome of the call being converted---matching call identity, message role, and lifecycle---rather than arbitrary business data. Locate $T$'s error channel and first consumer $C$.
  \item \emph{Establish correspondence.} Record positive evidence linking $S$'s failure class to $T$'s channel before $C$. Explicit field semantics on a dedicated adapter provide \emph{direct support} (MAF Python). Analogous inverse mappings or sibling tests yield \emph{conditional support}, whose remaining assumption is recorded explicitly (Table~\ref{tab:core}).
  \item \emph{Resolve competing contracts.} Check first-party negative tests, configuration options, and responsibility transfer before assigning a defect. Applicable first-party counterevidence overrides analogy or a working patch. If source authority cannot be established, mark the path \emph{unresolved}; if loss or transfer is intended, record a non-defect \emph{policy contrast} or exclusion.
  \item \emph{Test the declared consequence.} Execute $F_m$, $F_p$, and $S_o$ and record target and consumer outcomes together with the contractual basis and any remaining assumption.
\end{enumerate}

\subsection{Worked Cases: Composition and Policy}
\textbf{Composition (MAF Python, direct defect).}
MAF Python routes a failed call through two dedicated AG-UI serializers.
MAF documents \texttt{Content.exception} as the failed function call's exception message, and AG-UI documents \texttt{ToolMessage.error} as the tool-execution failure message~\cite{mafpythoncontent,aguimessages}.
Call identity and the live message lifecycle (client history sent via \texttt{post\_run}, normalized on ingress, passed to \texttt{agent.run}, and encoded by the Bedrock client~\cite{maflifecycle,bedrocktoolresult}) bind these semantics to the same call.
The original chain loses the error in both serializers and emits \texttt{status=success}.

\textbf{Policy contrast (MAF Go, permitted routing).}
MAF Go's \texttt{mcpWrapper.Call} wraps an MCP tool result into host content, and \texttt{toolautocall} builds a \texttt{FunctionResult}\allowbreak\texttt{Content} whose \texttt{Error} field drives the consecutive-error budget~\cite{mafgomcpmapper,mafgotoolautocall}.
At the evaluated revision, the wrapper returns a \texttt{nil} Go error for both successful calls and MCP \texttt{IsError=true} results, leaving \texttt{Error=nil} so the budget counts zero failures even though the raw MCP result remains attached.
MCP defines \texttt{isError=true} as a tool-execution failure without mandating a host Go error~\cite{mcptoolspec}.
Crucially, MAF Go's pinned wrapper unit test explicitly asserts a \texttt{nil} Go error while preserving raw \texttt{IsError=true} (Fig.~\ref{fig:go-code}e), and a later project-member clarification rejects MCP-specific handling in auto-call in favor of custom middleware~\cite{gopolicyclarification}.
We therefore classify Go as an executed \emph{policy contrast} rather than a defect.
Fig.~\ref{fig:go-code}f contrasts two ways to implement an error-counting alternative: a wrapper edit that breaks the \texttt{nil}-error return convention, and a target-construction edit that projects raw \texttt{IsError} into \texttt{Error} while preserving that convention.

\begin{figure*}[t]
\centering
\begin{minipage}[t]{0.485\textwidth}
\textbf{(a) Source: an in-band execution failure.}
\begin{lstlisting}[style=evidence]
return &mcp.CallToolResult{
  Content: text("permission denied"),
  IsError: true,
}, nil
\end{lstlisting}
\end{minipage}\hfill
\begin{minipage}[t]{0.485\textwidth}
\textbf{(b) Wrapper: payload kept, host error nil.}
\begin{lstlisting}[style=evidence]
result, err := w.session.CallTool(...)
if err != nil { return nil, wrap(err) }
contents := toAgentContent(result)
return contents, nil
\end{lstlisting}
\end{minipage}

\vspace{1pt}
\begin{minipage}[t]{0.485\textwidth}
\textbf{(c) Auto-call classifies the wrapper return.}
\begin{lstlisting}[style=evidence]
value, err := tl.Call(...)
if err != nil {
  return invocationResult{
    status: exception, err: err}
}
return invocationResult{
  status: completed, result: value}
\end{lstlisting}
\end{minipage}\hfill
\begin{minipage}[t]{0.485\textwidth}
\textbf{(d) Target construction bridges error to policy.}
\begin{lstlisting}[style=evidence]
if r.status == completed {
  return &FRC{Result: r.result} // Error=nil
}
frc := &FRC{Error: r.err}
...
if frc.Error != nil {
  errs = append(errs, frc.Error)
}
\end{lstlisting}
\end{minipage}

\vspace{1pt}
\begin{minipage}[t]{0.485\textwidth}
\textbf{(e) Native test requires a nil wrapper error.}
\begin{lstlisting}[style=evidence]
result, err := funcTool.Call(...)
if err != nil { t.Fatalf("Call error = %v", err) }
raw := rawMCPResult(result) // display helper
if !raw.IsError { t.Fatal("IsError=false") }
\end{lstlisting}
\end{minipage}\hfill
\begin{minipage}[t]{0.485\textwidth}
\textbf{(f) Two interventions populate the host error state.}
\begin{lstlisting}[style=evidence]
// causal wrapper intervention
if result.IsError {
  return nil, fmt.Errorf("MCP error: %s",
    jsonText(result))
}
// second experiment: target projection
return &FRC{Result: r.result,
  Error: mcpInBandExecutionError(
    r.result)}
\end{lstlisting}
\end{minipage}
\caption{MAF Go's conversion path and two alternative-policy edits at the pinned revision~\cite{mafgomcpmapper,mafgotoolautocall}. Panel (a) is the study fixture; (b)--(e) are abridged first-party source and test excerpts; (f) contrasts the wrapper edit (changes return convention) with target-construction projection (preserves \texttt{nil}-error wrapper return). \texttt{FRC} abbreviates \texttt{FunctionResultContent}; \texttt{text}, \texttt{toAgentContent}, \texttt{wrap}, and \texttt{rawMCPResult} are display shorthands, while \texttt{jsonText} retains its source name. Full source and patches are in the artifact.}
\label{fig:go-code}
\end{figure*}

\section{Study Design}
\label{sec:design}

\begin{figure*}[t]
  \centering
  \includegraphics[width=0.96\textwidth]{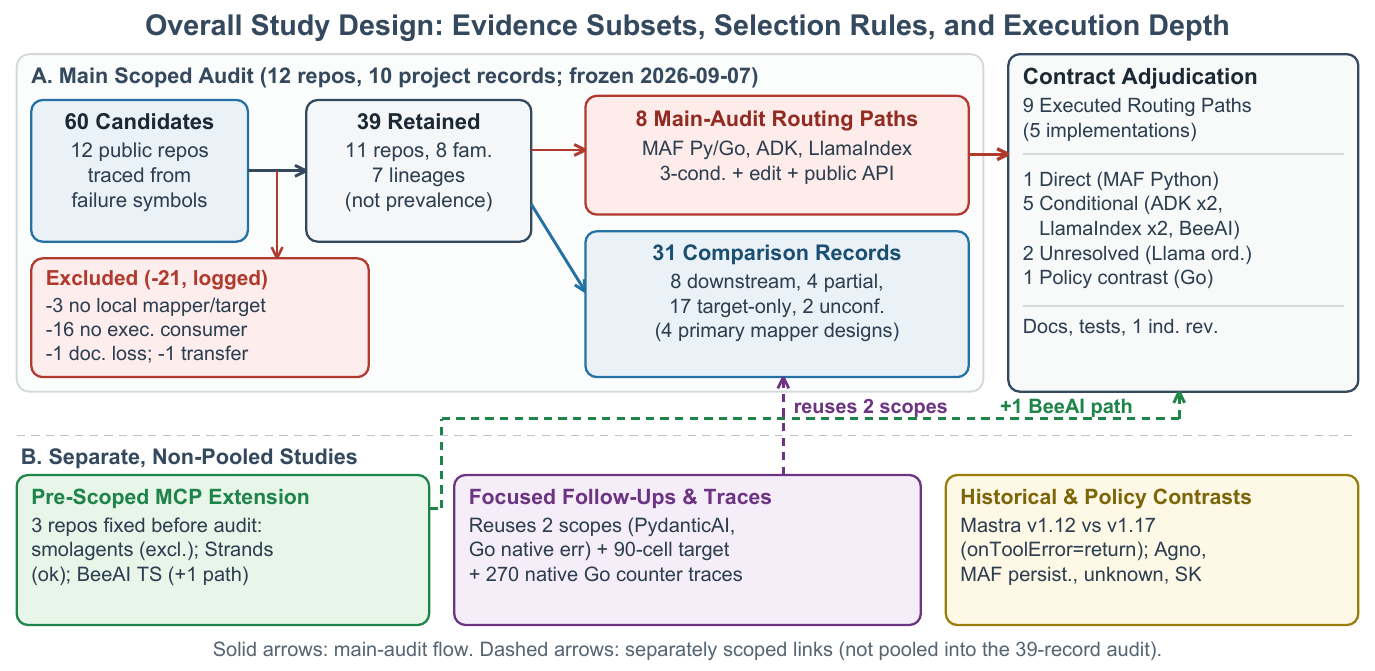}
  \caption{Overall study design showing how the frozen main audit (60 candidates $\rightarrow$ 39 retained = 8 routing paths + 31 comparison records) relates to three separately scoped, non-pooled studies: the pre-scoped MCP extension (yielding the 9th executed routing path, BeeAI TS), focused follow-ups and 270 native Go counter traces, and historical/policy contrasts.}
  \label{fig:study-design}
\end{figure*}

Figure~\ref{fig:study-design} presents the overall study architecture, separating the frozen main audit from three non-pooled studies so that each subset's selection rule, execution depth, and scope remain explicit.

\subsection{Scoped Audit, Screening Criteria, and Provenance}
\label{sec:scoped-audit}
We purposively selected public agent frameworks whose protocol, provider, workflow, or tool-result conversions could be inspected and executed locally without a private remote service.
At fixed revisions (roster and 60-candidate ledger frozen on 2026-09-07 23:59:59 UTC), enumeration began from public failure fields and types (\texttt{is\_error}, \texttt{exception}, \texttt{status}, and typed error content).
Within each inspected module, we traced aliases, helper constructors, serializers, exception/rejection branches, and callers until reaching either the first consumer or an exclusion criterion (for example, tracing MAF Go from \texttt{tool/mcptool} into \texttt{agent/harness/toolautocall}).
Search stopped once every occurrence of the target failure symbols had a recorded path or exclusion reason; distinct paths differ by source, mapper, target, consumer, lifecycle, or representation.

\textbf{Exclusion rules and ``executable consumer.''}
The 60 candidates span 12 repositories across 10 project records (LangChain accounts for three repositories).
We define an \emph{executable consumer} as a first-party framework or open-protocol branch downstream of the mapper that reads the host error channel and can run locally without remote provider credentials or a proprietary backend.
Screening excluded 21 candidates (all logged in \texttt{selection-ledger-final.csv}): 3 without an eligible local mapper or target carrier, 16 without an executable consumer (15 outbound provider serializers whose remote API consumer cannot execute deterministically offline, plus 1 external AG-UI replay client), 1 documented conversion loss (MAF persistence), and 1 explicit responsibility transfer (ADK error callback).
This left \textbf{39 retained records} across 11 repositories, 8 framework families (repositories released as one framework), and 7 framework lineages (grouping families with shared first-party implementation ancestry).

\textbf{Subsets and prior knowledge.}
The 39 retained records comprise \textbf{8 main-audit routing paths} (all validated at the consumer level with mapper edits) and \textbf{31 comparison records} with mixed execution depth (8 downstream, 4 partial downstream, 17 target-only, 2 unconfirmed).
The comparison records characterize mapper designs; they are neither a healthy control group nor a denominator for ecosystem defect prevalence.
Table~\ref{tab:origin} transparently discloses what was known before inspecting each implementation cluster versus the evidence produced by this study.

\begin{table}[t]
\caption{Prior case knowledge and evidence produced by this study.}
\label{tab:origin}
\centering
\footnotesize
\setlength{\tabcolsep}{2.2pt}
\begin{tabular}{>{\raggedright\arraybackslash}p{0.18\columnwidth}
                >{\raggedright\arraybackslash}p{0.31\columnwidth}
                >{\raggedright\arraybackslash}p{0.43\columnwidth}}
\toprule
System & Knowledge before inspection & Evidence produced by this study \\
\midrule
MAF Python & mechanism known; no case-specific seed & executed both serializers; isolated joint effect; edited source \\
MAF Go & specific local case evidence known & executed budget policy; edited mapper; 90-cell matrix + 270 native counter traces \\
Google ADK & mechanism known; no case-specific seed & executed two mappers and request paths; edited source \\
LlamaIndex & rewrapping known for part of cluster & executed four paths, two consumers, and public entries; edited source \\
BeeAI TS$^*$ & scope/revision fixed; outcome unknown & identified path; compared payload and host state; edited mapper; reran public entry \\
\bottomrule
\end{tabular}
\vspace{1pt}

\raggedright\footnotesize $^*$ Separately scoped MCP extension case.
\end{table}

\subsection{Qualitative Coding, Test-Coverage Audit, and Independent Review}
\textbf{Contract and design coding.}
For each executed routing path, we archived fixed snapshots of API docs, wire schemas, first-party tests, and relevant GitHub issues/PRs linked to the inspected symbols, then applied the four-step obligation procedure (Section~\ref{sec:model}).
To classify the 31 comparison records by primary mapper design (Table~\ref{tab:designs}) without overlap, we applied a frozen mutually exclusive precedence order: (1) preserve or unwrap an already typed failure; else (2) promote an explicit status to a typed host failure; else (3) record a caught or received failure in host state; else (4) map a source failure flag to a host error state.
All per-path assignments and rationales are archived in the artifact; because this is descriptive post-census coding rather than multi-rater classification, we do not claim inter-rater kappa for Table~\ref{tab:designs}.

\textbf{First-party test search and ``nearby'' coverage.}
At each pinned revision, we searched the repository's test suite for references to each registered path's source failure channel, mapper module, target carrier type, and downstream consumer policy.
We categorized first-party coverage per registered path into four disjoint tiers: \emph{nearby consumer} (a test exercises the registered consumer policy on the target failure channel, without driving the exact registered failed source through the mapper), \emph{target/carrier-only} (tests object construction or carrier conversion without the registered consumer), \emph{alternate path} (tests a separate parallel failure route in the same integration family), or \emph{none} (no first-party test connects the registered source failure channel to the mapper-to-consumer path; tests covering a separate source channel---such as MAF Go's native-Go-error budget tests, tracked separately as P3-03---or checking only raw payload retention without consumer routing do not qualify for P3-01).

\textbf{Independent static contract review.}
One independent reviewer---experienced with Python/TypeScript cross-protocol adapters and unaffiliated with any examined project---performed a static contract check on seven selected units plus a non-blind supplement separating ordinary-return, callback, MCP, outbound, and inbound subunits.
The reviewer reports inspecting fixed code and documentation before reading supplied discussions, without author guidance, external search, or native execution; the same reviewer completed the non-blind supplement without independently logged timestamps.
Both review packets and raw returns are preserved verbatim in the artifact for auditability rather than as an inter-rater reliability score (see Acknowledgments for AI-tooling disclosure).

\subsection{Execution, Interventions, and Separate Studies}
For all nine routing paths (8 main-audit + 1 BeeAI extension), we execute $F_m$, $F_p$, and $S_o$ through the real first-party consumer, stubbing only remote model or provider responses.
We then edit each implementation's mapper and rerun through public framework entry points (one path each for MAF Python, MAF Go, and BeeAI; two for ADK; four for LlamaIndex).
Table~\ref{tab:control-matrix} summarizes 60 case-level control checks across ten control families and six protocol cases (32 executed, 25 not applicable, 3 not run).

\begin{table}[t]
\caption{Control-check coverage across six protocol cases.}
\label{tab:control-matrix}
\centering
\footnotesize
\setlength{\tabcolsep}{2.0pt}
\renewcommand{\arraystretch}{1.02}
\begin{tabular}{>{\raggedright\arraybackslash}p{0.49\columnwidth}cccccc}
\toprule
Control & C1 & C2 & C3 & C4 & C5 & C6 \\
\midrule
\input{generated/control-matrix-rows.tex}
\end{tabular}
\vspace{1pt}

\raggedright\footnotesize C1--C6: MAF Python, MAF Go, ADK, LlamaIndex, BeeAI, and Strands. E = executed; N/A = interface or consumer does not expose the variation; NR = registered but not run (C5 sync/async; C6 call ID and public entry). Error words are diagnostic-looking text in a successful result.
\end{table}

Three separate, non-pooled studies complement the main audit (Fig.~\ref{fig:study-design}B):
\begin{itemize}
  \item \textbf{Pre-scoped MCP extension.} Before reading source, we fixed MCP module scopes and revisions for smolagents (excluded: externally owned mapper), Strands (preserves failure status), and BeeAI TypeScript (contributes the 9th routing path).
  \item \textbf{Focused follow-ups and native Go counter traces.} Reusing two comparison scopes, we ran connected preservation controls in PydanticAI (AG-UI loader $\rightarrow$ Anthropic request mapper) and unmodified MAF Go (native Go tool errors $\rightarrow$ auto-call budget). For MAF Go, we also ran a 90-cell state-space enumeration (all 30 non-empty \texttt{F}/\texttt{S} sequences of length 1--4 at limits 0, 1, and 3) under both wrapper and target-construction edits, plus read-only instrumentation of \texttt{autocall.go} capturing step-level native \texttt{errCount} traces across all 270 runs (90 cells $\times$ 3 variants).
  \item \textbf{Historical and policy contrasts.} We examined Mastra v1.12.0 vs.\ v1.17.3 (an issue-guided cross-version contrast featuring \texttt{onToolError=return}) alongside documented loss/transfer cases (Table~\ref{tab:legal}).
\end{itemize}

\begin{table*}[t]
\caption{Contract obligation judgments for all nine executed routing paths. Direct support applies to the specified source class and lifecycle, not maintainer patch approval; conditional judgments explicitly state their remaining assumption.}
\label{tab:core}
\centering
\footnotesize
\setlength{\tabcolsep}{3pt}
\renewcommand{\arraystretch}{1.05}
\begin{tabular}{>{\raggedright\arraybackslash}p{0.13\textwidth}
                >{\raggedright\arraybackslash}p{0.24\textwidth}
                >{\raggedright\arraybackslash}p{0.32\textwidth}
                >{\raggedright\arraybackslash}p{0.26\textwidth}}
\toprule
Path / disposition & Source and target channel & Positive evidence & Remaining assumption or counterevidence \\
\midrule
MAF Python P2-10: direct &
\texttt{Content.exception} $\leftrightarrow$ AG-UI \texttt{ToolMessage.error}; Bedrock status &
Both APIs define tool-execution failure; dedicated serializers preserve call ID; client sends history and server passes normalized messages to \texttt{agent.run}~\cite{mafpythoncontent,aguimessages,maflifecycle,bedrocktoolresult}. &
Two directional obligations in one composed path. Field optionality does not justify dropping a known failure on this lifecycle. \\
Go P3-01: policy contrast &
MCP \texttt{isError} vs.\ host \texttt{FRC.Error} &
Pinned wrapper test requires \texttt{nil} Go error and preserved raw failure~\cite{mafgomcpmapper}. &
Later maintainer clarification rejects MCP-specific auto-call handling~\cite{gopolicyclarification}; target projection is an alternative policy, not a required repair. \\
ADK P7-04/05: conditional &
\texttt{is\_error} on \texttt{FunctionResultStep} or \texttt{Delta} $\rightarrow$ \texttt{response["error"]} &
Same module's inverse mapping and round-trip test link the error member to the failure flag~\cite{adkinteractionssource,adkinteractionstest}. &
Assumes forward conversions are not intentionally asymmetric; no direct forward guarantee is documented. \\
LlamaIndex P9-01/02: unresolved &
Ordinary returned \texttt{ToolOutput} $\rightarrow$ outer \texttt{ToolOutput.is\_error} &
Host channel exists and is read by both registered policies~\cite{llamatooloutput,llamaerrorpolicy}. &
Ordinary return may be business payload; unlike callback override, authority is undocumented and questioned by a collaborator~\cite{llamaordinarydiscussion}. \\
LlamaIndex P9-03/04: conditional &
MCP \texttt{CallToolResult.}\allowbreak\texttt{isError} $\rightarrow$ \texttt{ToolOutput.}\allowbreak\texttt{is\_error} &
First-party MCP factory converts tools to \texttt{FunctionTool}; returned value is the same remote call's protocol result~\cite{llamamcpfactory}. &
Infers equivalent failure-state translation (not mandatory throwing). Community PRs remain unmerged in snapshot; ownership location is disputed. \\
BeeAI extension: conditional &
MCP \texttt{isError} $\rightarrow$ \texttt{ToolError} rejection &
MCP wrapper implements the base tool interface; same-language failure tests reject~\cite{beeaitsmcp,beeaitstoolbase,beeaitstsfailuretests}. &
Infers a shared execution-failure class. MCP does not mandate host exceptions; BeeAI Python's fix does not create a TS obligation. \\
\bottomrule
\end{tabular}
\end{table*}

\section{Results}
\label{sec:results}

\subsection{RQ1: Routing Observations and Defect Judgments}
Across the 39 retained main-audit records, 8 paths show matched consumer-level routing differences spanning four implementation clusters across three lineages (MAF Python: 1, MAF Go: 1, Google ADK: 2, LlamaIndex: 4).
The pre-scoped BeeAI TypeScript extension adds a 9th path and 5th implementation.
Within multi-path clusters, ADK's two paths test related forward conversions (step vs.\ streaming delta), and LlamaIndex's four paths pair two source forms with two consumers around shared reconstruction logic---testing applicability and policy effects, not independent root causes.

Table~\ref{tab:core} reports the obligation verdict for every path.
Among the 9 executed paths, \textbf{1 has direct contract support} (MAF Python P2-10), \textbf{5 are conditional} (ADK P7-04/05, LlamaIndex MCP P9-03/04, and BeeAI TS), \textbf{2 are unresolved} (LlamaIndex ordinary returns P9-01/02), and \textbf{1 is a policy contrast} (MAF Go P3-01).
Excluding every unverified correspondence assumption leaves one directly supported composed defect in MAF Python.

For MAF Python, both API specifications bind documented failure semantics to the same call across client history serialization and server normalization~\cite{mafpythoncontent,aguimessages,maflifecycle,bedrocktoolresult}, and the independent static reviewer confirmed both directional obligations.
For LlamaIndex, the reviewer separated arbitrary ordinary returns (unresolved) from explicit callback overrides (documented contract) and the dedicated MCP factory (conditional); unmerged community PRs in the September 16 snapshot and collaborator skepticism over ordinary returns~\cite{llamaordinarydiscussion,llamamcpfactory} keep these cases distinct.
Crucially, in all 9 paths, experimental targets construct or decode cleanly and preserve diagnostic text (with Go and BeeAI preserving the entire raw source object), confirming that valid objects and retained error text do not imply host failure recognition.

\subsection{RQ2: Mapping Designs, Contracts, and Test Gaps}
In all 9 routing paths---and in 25 of the 31 historical comparison records---the target object defaults to success unless the mapper explicitly activates the host error channel.
Table~\ref{tab:designs} classifies the 31 comparison records under our precedence order into four primary mapper designs.
All four designs can preserve failure status; the invariant is that the boundary explicitly writes the discriminator, promotes failure to a typed error channel, or preserves an existing typed error without resetting it.

\begin{table}[t]
\caption{Primary mapper designs in the 31 historical comparison records (mutually exclusive precedence order).}
\label{tab:designs}
\centering
\footnotesize
\setlength{\tabcolsep}{2.0pt}
\begin{tabular}{>{\raggedright\arraybackslash}p{0.60\columnwidth}rr}
\toprule
Observed mapping design & Records & \shortstack{Targets defaulting\\to success} \\
\midrule
Map the source failure flag to host error state & 10 & 9 \\
Promote status to typed failure & 8 & 5 \\
Record a caught/received failure in host state & 10 & 9 \\
Preserve/unwrap typed failure & 3 & 2 \\
\bottomrule
\end{tabular}
\end{table}

\begin{table*}[t]
\caption{Documented exceptions and cases excluded from preservation obligations.}
\label{tab:legal}
\centering
\footnotesize
\setlength{\tabcolsep}{3.0pt}
\begin{tabular}{>{\raggedright\arraybackslash}p{0.12\textwidth}
                >{\raggedright\arraybackslash}p{0.36\textwidth}
                >{\raggedright\arraybackslash}p{0.28\textwidth}
                >{\raggedright\arraybackslash}p{0.15\textwidth}}
\toprule
Case & Documented behavior & Evidence at pinned revision & Disposition \\
\midrule
MAF persistence & Process-local \texttt{Error} is deliberately absent after serialization. & serializer and first-party negative test~\cite{mafgopersistence} & documented loss \\
Agno MCP & Failed MCP output is assigned to ordinary \texttt{ToolResult} text for the model loop. & source comment and failed-result regression test~\cite{agnomcpmapper} & explicit transfer \\
MAF unknown call & With \texttt{TerminateOnUnknownCalls=false}, a generated not-found result continues execution. & configuration comment and both policy branches in test~\cite{mafgotoolautocall} & configured transfer \\
Semantic Kernel & No applicable local failure target exists for the examined conversion. & fixed conversion source~\cite{semanticmcpmapper} & no-target gate \\
\bottomrule
\end{tabular}
\end{table*}

Because the 31 comparison records have mixed execution depth (Fig.~\ref{fig:study-design}A)---and downstream execution alone does not prove status sensitivity (e.g., P5-01's scripted model branches on message presence rather than error status)---we ran two focused connected controls.
In PydanticAI (P4-09), an AG-UI failed tool message loads as a \texttt{ToolReturnPart} with \texttt{outcome=failed} and drives Anthropic's request mapper to \texttt{is\_error=true}; the matched success with identical error-like text produces \texttt{false}, and erasing only the intermediate \texttt{outcome} also flips the request to \texttt{false} while keeping text and call ID intact.
In unmodified MAF Go, a native Go tool error stops auto-call at limit~0 and populates \texttt{Error} at limit~1, whereas matched successes continue with \texttt{Error=nil}.

Table~\ref{tab:legal} and Table~\ref{tab:evidence-increment} show how contract evidence changes concrete test oracles.
A naive target-field assertion would flag MAF persistence's deliberate exclusion of process-local \texttt{Error}; forcing an unknown call to terminate changes consumer behavior yet violates \texttt{TerminateOn}\allowbreak\texttt{UnknownCalls=false}.
Conversely, MAF Python's same-call lifecycle requires preserving the failure.
The correct oracle therefore comes from the contract rather than a blanket rule to throw or halt.

\input{generated/evidence-increment.tex}

\textbf{First-party test coverage gaps.}
Across the 8 main-audit routing paths, 4 had a nearby-consumer test, 2 had only a target/carrier test, and 2 had no nearby first-party test; \textbf{none} passed the exact failed source result across both mapper and consumer.
(Among the 31 comparison records, first-party tests covered a nearby consumer in 12, a target object in 13, an alternate path in 5, and none in 1.)
For example, MAF Go's wrapper test checks that raw MCP failure data survives with a \texttt{nil} Go error, while separate auto-call tests check the error budget for native Go errors (comparison path P3-03)---neither connects an in-band MCP failure across both components, leaving P3-01 in \emph{none}~\cite{mafgomcpmapper,mafgotoolautocall}.
Similarly, LlamaIndex tests callback-supplied \texttt{ToolOutput.is\_error} overrides at the registered consumer policies (\emph{nearby consumer}), leaving direct-return and MCP reconstruction untested.

\subsection{RQ3: Deterministic Consequences and Mechanisms}
\label{sec:rq3}
Routing differences manifest either in outgoing provider requests (MAF Python and ADK encode failed calls with the same machine-readable status as successes) or in runtime control (MAF Go never advances its error budget; LlamaIndex terminates via \texttt{StopEvent} under \texttt{return\_direct=True} or suppresses \texttt{error\_on\_tool\_}\allowbreak\texttt{error=True} exceptions~\cite{llamaerrorpolicy}; BeeAI logs a normal step instead of \texttt{ToolError}).
Across all five implementations, editing the mapper and rerunning through public APIs reproduces the consumer response observed under $F_p$ while keeping successful controls (including error-worded successes) on the success path (Table~\ref{tab:interventions}).
We also reproduced one representative path per mechanism and its controls in a second environment.

\begin{table}[!t]
\caption{MAF Python: dual-serializer composition and empty-string boundary.}
\label{tab:factorial}
\centering
\footnotesize
\setlength{\tabcolsep}{2.4pt}
\renewcommand{\arraystretch}{1.05}
\begin{tabular}{ccccc}
\toprule
\multicolumn{5}{l}{A. Original 2$\times$2 factorial (\texttt{exception=denied})} \\
\midrule
\shortstack{Outbound\\edit} & \shortstack{Inbound\\edit} &
\shortstack{Wire\\error} & \shortstack{Rebuilt\\exception} &
\shortstack{Bedrock\\status} \\
\midrule
-- & -- & null & null & success \\
yes & -- & denied & null & success \\
-- & yes & null & null & success \\
yes & yes & denied & denied & error \\
\midrule
\multicolumn{5}{l}{B. Schema-compatible candidate, both serializers edited} \\
\midrule
\multicolumn{2}{c}{Source exception} & Wire & Rebuilt & Bedrock \\
\multicolumn{2}{c}{\texttt{None}} & omitted & \texttt{None} & success \\
\multicolumn{2}{c}{\texttt{""}} & \texttt{""} & \texttt{""} & success \\
\multicolumn{2}{c}{denied} & denied & denied & error \\
\bottomrule
\end{tabular}
\vspace{1pt}

\raggedright\footnotesize \texttt{denied} abbreviates ``permission denied.'' Panel~B tests each value with two payloads (empty and error-worded), Bedrock unchanged.
\end{table}

\begin{table*}[t]
\caption{Effects of host-error-channel interventions and mapper edits. Public-API reruns replace only remote model or provider responses.}
\label{tab:interventions}
\centering
\footnotesize
\setlength{\tabcolsep}{2.4pt}
\renewcommand{\arraystretch}{1.04}
\begin{tabular}{>{\raggedright\arraybackslash}p{0.10\textwidth}
                >{\raggedright\arraybackslash}p{0.155\textwidth}
                >{\raggedright\arraybackslash}p{0.185\textwidth}
                >{\raggedright\arraybackslash}p{0.235\textwidth}
                >{\raggedright\arraybackslash}p{0.235\textwidth}}
\toprule
System & Host error-state comparison & Mapper edit and scope & Observed change & Preserved observations and scope \\
\midrule
MAF Python & \texttt{exception} null vs.\ nonempty & edit both serializers; rerun 1 path & Bedrock \texttt{status}: success $\rightarrow$ error for ``permission denied'' & Preserved: text, call ID, tested success; scope: public API \\
MAF Go: wrapper edit & wrapper return: \texttt{nil} vs.\ non-\texttt{nil} Go error & return Go error; public API, 90 cells + 90 traces & limit 0: continue $\rightarrow$ stop via short-circuit (\texttt{errCount}=0); non-stopping failures advance \texttt{errCount} & Preserved: diagnostic, ID, tested success; changes wrapper convention \\
MAF Go: target edit & \texttt{FRC.Error} nil vs.\ set & project raw \texttt{IsError}; public API, native suites, 90 cells + 90 traces & limit 0: \texttt{errCount} 0 $\rightarrow$ 1, continue $\rightarrow$ stop ($c>L$); matches wrapper stop points in all 90 cells & Preserved: diagnostic, ID, raw result, \texttt{nil} wrapper error, tested success \\
Google ADK & \texttt{response}\allowbreak\texttt{["error"]} absent vs.\ present & select error member; rerun 2 paths via public API & request \texttt{is\_error}: false $\rightarrow$ true (\texttt{FunctionResultStep}/\allowbreak\texttt{Delta}) & Preserved: ID, result meaning, successful request \\
LlamaIndex & rebuilt \texttt{is\_error} false vs.\ true & preserve/project status; rerun 4 paths via public APIs & direct: \texttt{StopEvent} $\rightarrow$ \texttt{AgentInput}; policy: no exception $\rightarrow$ raised & Preserved: diagnostic, tested policy settings \\
BeeAI TS$^*$ & \texttt{ToolError} absent vs.\ present & reject failed MCP result; rerun extension via public API & \texttt{step.error}: null $\rightarrow$ \texttt{ToolError} & Preserved: ID, diagnostic, two successful results \\
\bottomrule
\end{tabular}
\end{table*}

\textbf{MAF Python: paired serializers and the empty-string gap.}
In MAF Python, failure status must cross both outbound and inbound AG-UI serializers.
Table~\ref{tab:factorial}A shows our 2$\times$2 factorial edit for \texttt{exception="permission denied"}: editing only the outbound serializer restores the wire error, which the inbound serializer discards; editing only the inbound serializer has no wire error to read; both edits together are necessary and sufficient to restore \texttt{status=error} while preserving call ID \texttt{call-1} and error-worded success controls.

A compatibility follow-up across eight inputs and five edit variants revealed two subtler boundaries.
First, the pinned AG-UI TypeScript schema rejects \texttt{error:null} on successful results; revising the edit to \emph{omit} \texttt{error} when \texttt{exception} is \texttt{None} passes every schema check (eight inputs, four mixed-call results, two dictionary controls) and preserves all 128 native adapter tests.
Second, Table~\ref{tab:factorial}B separates value preservation from consumer interpretation: both MAF's constructor and AG-UI's \texttt{z.string().optional()} accept an empty string \texttt{""}~\cite{mafpythoncontent,aguimessages}, and the revised serializers carry \texttt{""} faithfully end-to-end, yet Bedrock evaluates \texttt{if content.exception} (Python truthiness) and still emits \texttt{status=success}~\cite{bedrocktoolresult}.
Because the inspected docs do not define empty-string semantics, we report this as an interpretation gap rather than a second confirmed defect.

\textbf{LlamaIndex: policy-dependent control flow.}
Rebuilding an outer \texttt{ToolOutput} resets \texttt{is\_error} to \texttt{False} for both ordinary returns (P9-01/02) and MCP factory calls (P9-03/04).
Under the tested non-default setting (\texttt{return\_\allowbreak direct=True}), the consumer terminates via \texttt{StopEvent}, whereas preserving failure yields \texttt{AgentInput} and \emph{continues} the agent loop.
Under \texttt{error\_on\_tool\_\allowbreak error=True}, preserving failure raises an exception instead.
The correct response to failure thus depends on active policy---not always stopping execution.
Callback-supplied \texttt{ToolOutput} follows a separate override contract and stays intact~\cite{llamatooloutput,llamaerrorpolicy,llamamcpfactory}.

\textbf{MAF Go: bounded state space, convention-preserving projection, and native counter traces.}
Under the original mapper, MAF Go consumes entire failing sequences of 2, 3, and 5 calls at limits 0, 1, and 3 without halting; both edits stop after 1, 2, and 4 failures.
Enumerating all 30 non-empty \texttt{F}/\texttt{S} sequences of length 1--4 at limits 0, 1, and 3 (90 sequence--limit combinations; one tool call per iteration) shows that 78 combinations contain a failure, and either intervention changes the final stop/continue decision in exactly 39 of them (26 at limit~0, 12 at limit~1, 1 at limit~3; Table~\ref{tab:state-space}).
Under the original mapper, tested MCP failures are not counted ($c_t=0$ throughout).
Under the target-construction edit, starting from $c_0=0$ with error limit $L$, every call updates \texttt{errCount} by
\[
c_t =
\begin{cases}
c_{t-1}+1, & \text{if call } t \text{ fails},\\
0, & \text{if call } t \text{ succeeds},
\end{cases}
\]
and stops when $c_t > L$.
Under the wrapper edit, every non-stopping step follows the same recurrence, whereas a failing call entered with $c_{t-1}=L$ short-circuits before incrementing \texttt{errCount} and stops on that same call (leaving $c_t=L$).

To directly validate internal counter state beyond termination checks, we added a read-only package-internal trace hook to \texttt{autocall.go} (default \texttt{nil}; both unmodified and target-edit builds pass the full native \texttt{tool/mcptool} and \texttt{agent/harness/toolautocall} suites) and traced all 90 combinations across all three variants (\textbf{270 native traced executions}).
Across all 270 runs, native stopping points match Table~\ref{tab:state-space}, original runs keep \texttt{errCount=0} throughout, target-edit steps follow $c_t$ through stopping, and wrapper-edit runs follow $c_t$ on every non-stopping step before short-circuiting at $c_{t-1}=L$.

\begin{figure*}[t]
  \centering
  \includegraphics[width=0.96\textwidth]{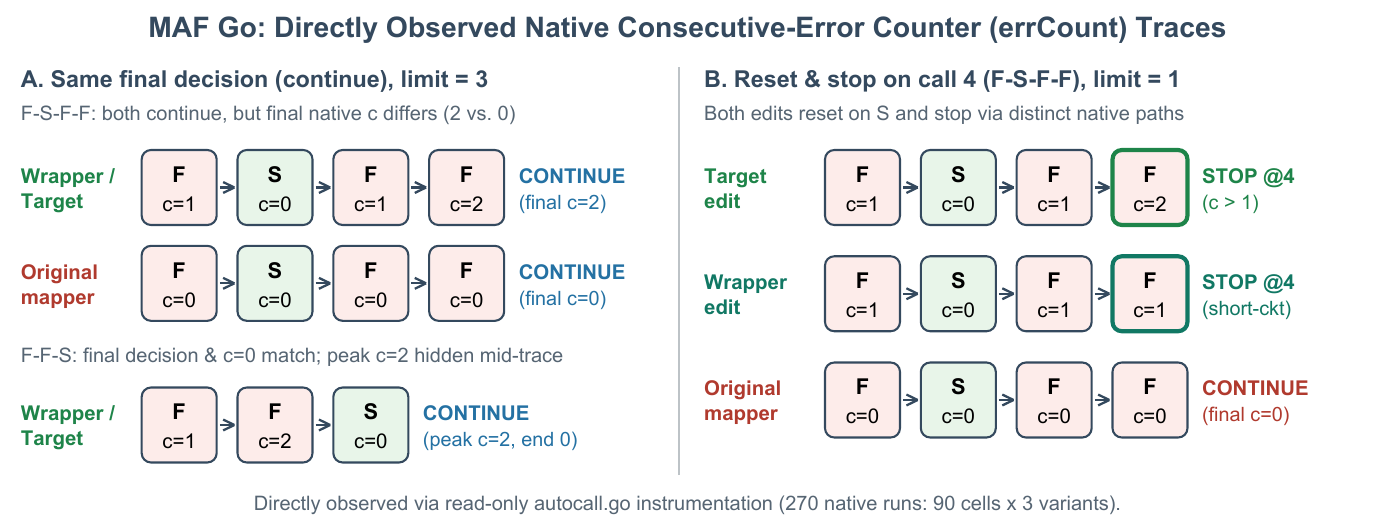}
  \caption{Directly observed native \texttt{errCount} traces from read-only \texttt{autocall.go} instrumentation across 270 runs (90 sequence--limit cells $\times$ 3 variants). Panel~A confirms that identical \texttt{CONTINUE} decisions conceal divergent final counters (\texttt{F-S-F-F}: 2 vs.\ 0) as well as mid-trace peaks later reset by success (\texttt{F-F-S}: peak 2, final 0). Panel~B shows both edits resetting on \texttt{S} and halting at call~4 at limit~1 via distinct native stopping paths.}
  \label{fig:go-trace}
\end{figure*}

Direct native tracing reveals two findings invisible to termination-only checks (Fig.~\ref{fig:go-trace}):
\begin{enumerate}
  \item \emph{All 39 identical-decision failure runs diverge natively in internal state.} In every one of the 39 failure-containing combinations where original and edited runs both \texttt{continue}, native \texttt{errCount} diverges on at least one step. In \textbf{21 of 39}, the final native counter itself differs (1--3 vs.\ 0)---for example, \texttt{F-S-F-F} at limit~3 natively traces \texttt{[1, 0, 1, 2]} under both edits versus \texttt{[0, 0, 0, 0]} under the original mapper (Fig.~\ref{fig:go-trace}A). In the remaining \textbf{18 of 39}, a trailing success resets \texttt{errCount} back to 0 after a nonzero peak (e.g., \texttt{F-F-S} at limit~3 traces \texttt{[1, 2, 0]} vs.\ \texttt{[0, 0, 0]}), so even an end-of-run counter check would miss the mid-trace divergence without step-level tracing.
  \item \emph{Both interventions halt identically via distinct native paths.} On stopping calls where pre-call $c_{t-1}=L$ (e.g., call~4 of \texttt{F-S-F-F} at limit~1; Fig.~\ref{fig:go-trace}B), the wrapper edit triggers an exception short-circuit inside \texttt{processFunction}\allowbreak\texttt{Calls} before incrementing (\texttt{[1, 0, 1, 1]}), whereas the target-construction edit flows into \texttt{updateConsecutiveError}\allowbreak\texttt{CountOrThrow} and increments past the limit (\texttt{[1, 0, 1, 2]}). Crucially, the target-construction edit matches all 90 stopping decisions while leaving \texttt{mcpWrapper.Call}'s \texttt{nil}-error contract and raw MCP result intact.
\end{enumerate}

\begin{table}[t]
\caption{MAF Go: final stop-decision changes and native counter divergence across 90 sequence--limit combinations (270 traced runs).}
\label{tab:state-space}
\centering
\footnotesize
\setlength{\tabcolsep}{2.4pt}
\renewcommand{\arraystretch}{1.08}
\begin{tabular}{rrrrrr}
\toprule
Limit & \shortstack{Cells} & \shortstack{With\\failure} & \shortstack{Decision\\changed} & \shortstack{Decision\\same} & \shortstack{Same-decision native\\state diverged (end$\ne$0 / peak)} \\
\midrule
0 & 30 & 26 & 26 & 0 & 0 (0 / 0) \\
1 & 30 & 26 & 12 & 14 & 14 (7 / 7) \\
3 & 30 & 26 & 1 & 25 & 25 (14 / 11) \\
\midrule
Total & 90 & 78 & 39 & 39 & 39 (21 / 18) \\
\bottomrule
\end{tabular}
\vspace{1pt}

\raggedright\footnotesize Wrapper and target-construction edits match on every cell. Among the 39 same-decision failure cells, ``end$\ne$0'' counts cells ending with native $c>0$; ``peak'' counts cells peaking at $c>0$ before a trailing \texttt{S} resets $c$ to 0.
\end{table}

\textbf{BeeAI TypeScript: channel change versus payload preservation.}
BeeAI's original MCP wrapper returns an \texttt{MCPToolOutput} whose JSON preserves \texttt{isError=true}, yet the promise resolves normally.
Editing the wrapper to reject with \texttt{ToolError} triggers \texttt{RequirementAgent}'s error handler (\texttt{step.error = ToolError})~\cite{beeaitsrequirement} while keeping both tested success variants resolving normally.
Because rejection changes the host return type, this edit preserves diagnostic text and call ID rather than the full serialized MCP object.

\subsection{Maintenance and Evolution Evidence}
Two evolution cases corroborate these boundary patterns.
First, BeeAI merged a Python PR mapping MCP \texttt{isError} to \texttt{ToolError}~\cite{beeaipr1065}, while the pinned TypeScript implementation still resolves normally.
Second, Mastra provides a cross-version contrast outside the main audit: via the same public \texttt{listTools()}/\texttt{execute()} entry, v1.12.0 resolves normally for both failed and successful MCP calls, whereas v1.17.3 rejects failed calls by default and adds \texttt{onToolError=return} for explicit responsibility transfer~\cite{mastraissue18481,mastrapr18482}.
Across nine status--content conditions (empty, diagnostic, and success-worded text), v1.17.3 default mode and edited v1.12.0 reject all three failed-status conditions and resolve all six successful/omitted conditions, while \texttt{onToolError=return} cleanly separates documented transfer from silent status loss.

\section{Implications for Maintenance}
\label{sec:implications}
Rather than generic testing advice, each mechanism in Section~\ref{sec:results} points to a concrete blind spot in how agent integrations are currently tested and maintained:

\textbf{1. Test across composed conversions and all three value states.}
MAF Python shows that fixing or testing one serializer in isolation cannot reveal a downstream loss when an adjacent serializer also drops the field, and schema checks alone miss empty-string consumer behavior.
Regression suites for multi-hop adapters should pass a single failed call end-to-end through every serializer to the first consumer and test \emph{absent} (\texttt{None}/omitted), \emph{empty} (\texttt{""}), and \emph{nonempty} failures against wire schemas and consumer branches.

\textbf{2. Check preserved interface contracts alongside control behavior.}
Pairing a machine-readable failure with a successful result containing error words (``permission denied'') ensures the consumer reacts to host status rather than message text.
When modifying conversion code, verify both the new control path and existing payload/return contracts: in MAF Go, projecting \texttt{IsError} at target construction activates the budget without breaking \texttt{mcpWrapper.Call}'s \texttt{nil}-error contract.

\textbf{3. Assert step-level policy traces, not only termination.}
Our 270 native Go traces show that termination assertions miss 39 of 78 failure-containing sequence--limit combinations, and end-of-run counter checks still miss 18 combinations where a trailing success resets a nonzero peak.
Stateful-policy tests (error budgets, retries, circuit breakers) should cover consecutive failures, reset sequences (\texttt{F-S-F-F}, \texttt{F-F-S}), and documented limits while inspecting step-level counters.

\textbf{4. Derive the test oracle from the contract and guard permitted exceptions.}
Raising an exception, halting, continuing an agent loop (LlamaIndex \texttt{return\_direct}), or transferring error text to the model (Agno, Mastra \texttt{onToolError=return}) can each be the right behavior.
Include documented exclusions (e.g., MAF persistence) and configured transfer options as explicit negative controls so a fix for status loss does not break permitted behaviors.

\section{Related Work}
Failed error propagation examines whether a corrupted program state becomes observable at a test oracle~\cite{jahangirova2020failed}; our Go trace study shares this observability concern, showing that identical continue decisions conceal divergent native counters.
Propagated error-handling bugs~\cite{liu2025peh} and cross-system interaction failures~\cite{tang2023csi} study broader fault propagation.
Our focus is specific to agent integrations: when a failed result is valid data, which conversion must activate the host error channel?

Recent empirical studies classify agent-framework bugs and transfer triggering scenarios across frameworks~\cite{zhang2026agentbugs}, while HarnessFix traces failed trajectories to harness code and validates patches via regression tests~\cite{chen2026harnessfix}.
Our work complements trajectory-driven repair by showing how contract analysis sets the test oracle and observation point before treating silent failures as bugs (Table~\ref{tab:evidence-increment}).
Runtime enforcement systems such as AgentProp, verified tool calls, and AgentSpec~\cite{gurram2026agentprop,mansoor2026verified,wang2025agentspec} mitigate errors during execution, and MCP conformance suites validate wire schemas~\cite{mcpconformance}.
We target the gap between wire validity and host control flow.

\section{Threats to Validity}
\textit{Selection and generalizability.}
Purposive sampling and issue-informed discovery support in-depth mechanism analysis across five implementations rather than ecosystem-wide prevalence estimates.
The 31 comparison records have mixed execution coverage and are not a prevalence denominator.

\textit{Construct validity.}
Table~\ref{tab:core} separates obligation strength explicitly: only MAF Python P2-10 carries direct contract support without an unverified correspondence assumption, and working edits never resolve disputed obligations.
Our single independent static reviewer inspected author-selected fixed packets (including a non-blind supplement) without executing code or logging independent timestamps; this supports auditability of reasoning rather than inter-rater reliability or automatic discovery.
Table~\ref{tab:designs} reflects descriptive precedence coding without multi-rater agreement, and we have not evaluated automatic detection, new-module discovery, or any empirical advantage over ordinary code review.

\textit{Execution and instrumentation.}
Mapper edits, error-worded success controls, public-API reruns, and second-environment reproductions strengthen causal attribution.
Our Go counter trace hook is strictly read-only (default \texttt{nil}), verified not to alter any native package test or 90-cell stopping decision; sequence tests cover one tool call per iteration rather than mixed multi-tool turns.
Observations end at the first status-sensitive consumer; downstream LLM recovery from retained error text and production-patch safety remain outside scope.

\textit{Evolution.}
Only Mastra has a cross-version run and BeeAI Python adds source evidence; neither measures recurrence.

\section{Artifact Structure}
The public artifact archives pinned source snapshots, contract packets, both static review returns, all 60 screening records, raw logs, mapper patches, validators, the 90-cell Go matrix and 270 native counter traces (\texttt{artifact/\allowbreak go-counter-trace/}), both connected controls, the AG-UI schema/native-test suite, and figure scripts.
A SHA-256 manifest and validators verify integrity offline.

\section{Conclusion}
Failure data and host failure handling can diverge sharply at agent integration boundaries.
Across nine paths in five implementations, matched executions, mapper edits, and contract analysis link this divergence to request encoding, error budgets, exceptions, and loop finalization while separating one directly supported defect from conditional, unresolved, and permitted-policy cases.
MAF Python shows why fixing one serializer leaves outgoing status unchanged and why an empty error string still evaluates to success under a truthiness check.
MAF Go---backed by 270 directly instrumented native counter traces---shows why identical continue decisions conceal internal counter divergence and how target-level projection preserves wrapper contracts.
Together, these findings make regression checks precise: identify the authoritative failure, establish preservation obligations from the contract, and verify host error state and step-level behavior.

\section*{Acknowledgments}
Generative AI systems (OpenAI GPT/Codex and Google Gemini) assisted with initial source exploration, probe, Go instrumentation, and figure scripts, plus manuscript drafting and revision across Sections~I--IX.
The author reviewed, executed, and verified all scripts, outputs, citations, and claims, and assumes full responsibility for the work.

\section*{Data Availability}
Artifact and scripts (tag \texttt{saner2027-camera-ready}):\\
\url{https://github.com/chuzhitairan/failure-identity-preservation}

\clearpage
\bibliographystyle{IEEEtran}
\bibliography{references}

\end{document}

%% file: generated/control-matrix-rows.tex
Explicit false vs. omitted & N/A & N/A & N/A & N/A & E & E \\
Empty failure content & N/A & E & E & E & E & E \\
Success with error words & E & E & E & E & E & E \\
Stream / non-stream & N/A & N/A & E & N/A & N/A & N/A \\
Sync / async & N/A & N/A & N/A & E & NR & N/A \\
Failure--success--failure reset & N/A & E & N/A & N/A & N/A & N/A \\
Call ID preserved & E & E & E & N/A & E & NR \\
Diagnostic preserved & E & E & E & E & E & E \\
Public API & E & E & E & E & E & NR \\
Limits 0 / 1 / 3 & N/A & E & N/A & N/A & N/A & N/A \\
\bottomrule

%% file: generated/evidence-increment.tex
\begin{table}[t]
\caption{What each evidence layer establishes.}
\label{tab:evidence-increment}
\centering
\small
\setlength{\tabcolsep}{2.8pt}
\begin{tabular}{>{\raggedright\arraybackslash}p{0.20\columnwidth}>{\raggedright\arraybackslash}p{0.73\columnwidth}}
\toprule
Layer & What the evidence establishes and what remains \\
\midrule
Object construction & All five routing implementations accept the experimental target. This establishes validity, not correct routing or public-API reachability. \\
Target assertion & Locates the host-state difference, but also flags persistence's documented omission. A difference is not yet a defect. \\
Intervention & Changes consumer behavior, including under a permitted continuation policy. Establishes dependence, not the required policy. \\
Contract + consumer & Supports the Python defect, retains conditional correspondences, and separates Go's policy and ordinary-return uncertainty. Exact source authority and lifecycle matter. \\
\bottomrule
\end{tabular}
\vspace{1pt}

\raggedright\footnotesize Synthesizes the evidence-layer comparison across ten
reference cases archived in the artifact (the five routing implementations plus
Strands, Semantic Kernel, Agno, MAF persistence, and MAF unknown-call); this
compares evidence roles rather than scoring an automated detector.
\end{table}